\documentclass[sigconf,nonacm]{acmart}

\setcopyright{none}
\renewcommand\footnotetextcopyrightpermission[1]{}
\usepackage{array}
\usepackage{tikz}
\usetikzlibrary{positioning}

\begin{document}

\title{Filesystems for AI Agents: A Survey of Architectural Patterns and Open Design Questions}

\author{Rohan Puri}
\affiliation{%
  \institution{Dell Technologies}
  \city{Hopkinton}
  \state{MA}
  \country{USA}
}
\email{rohan.puri@dell.com}

\begin{abstract}
Agents built on large language models keep their working state in files: plans, notes, intermediate results, and memory that has to outlast a session.
In roughly two years this habit has produced a range of storage designs that the storage literature has only begun to record.
They include filesystems backed by SQLite and PostgreSQL, stackable kernel filesystems, copy-on-write layers in userspace, namespaces generated on demand from other stores, and managed services that synchronize into a sandbox.
We survey seventeen such systems and three research prototypes from a storage-systems point of view.
We group them into six families according to what stands between an agent's file operation and stable storage, and compare them on substrate, interface, isolation, consistency, history, and the location of the authoritative copy.
Most of the mechanisms are familiar; what has changed is the caller, which is unreliable, runs in short-lived sandboxes in very large numbers, and is itself a model that can be asked to make decisions.
We describe six patterns in how the designs respond.
Copy-on-write is rebuilt at every layer, control operations move into the namespace, history is kept where a conventional system would roll back (an argument that self-securing storage made in 2000), working copies are local while authority is remote, the writer is denied the right to commit, and reclamation and conflict repair are handed to a model.
We then take up eight questions that the designs leave open, on atomicity, crash consistency, provenance, copy-on-write granularity, cache coherence, concurrency, state mobility, and workload characterization.
We consider the last the most pressing: the mix of file operations an agent issues has not been published, and several of the other questions wait on it.
\end{abstract}

\maketitle

\section{Introduction}

A language model retains nothing between invocations except what is put back into its context window, and the window is small next to the work now given to agents. A coding agent that spends an hour on one bug will read source files, search the tree, write itself a plan, edit code, run builds and tests that leave output of their own, and sometimes abandon the attempt and begin again. Almost all of that state passes through a filesystem.

The usual explanation is that models already know how to use one. Their training data is full of repositories, shell sessions, and logs, and current models are trained specifically to traverse filesystems, so an agent can list a directory, search it with \texttt{grep}, and read a range of lines from a file without being given a schema~\cite{langchain-fs-blog, oracle-fs-db}. Files are also how developers give agents standing instructions for a project. One study collected 2{,}303 such context files, among them \texttt{AGENTS.md} and \texttt{CLAUDE.md}, from 1{,}925 repositories and found that they evolve much as configuration code does, through frequent small additions~\cite{agent-readmes}.

Storage built for this use has appeared quickly. AgentFS keeps an agent's whole filesystem in a single SQLite file~\cite{agentfs}. TigerFS mounts a PostgreSQL database as a directory tree~\cite{tigerfs}. LangChain's Deep Agents routes file operations to pluggable backends~\cite{deepagents}, and Anthropic's MCP Filesystem Server exposes them as protocol tools~\cite{mcp-fs-server}. Among hosted platforms, Anthropic mounts versioned memory stores into agent sandboxes~\cite{anthropic-memory}, Letta has rebuilt its agents' memory as a Git repository~\cite{letta-context-repos}, Cloudflare gives each agent session a repository of its own~\cite{cloudflare-artifacts}, and Box synchronizes its content into a directory inside the sandbox~\cite{box-mount}. JuiceFS, a general-purpose distributed filesystem, is now offered for agent workspaces as well~\cite{juicefs-agents}.

During 2026 the subject reached the systems research venues. YoloFS, published at SOSP, pairs a study of 290 public reports of filesystem misuse by agents with a filesystem designed in response~\cite{yolofs}. A group of checkpoint and branching systems treats the capture of agent state as a runtime primitive~\cite{crab, deltabox, branchfs}. Other studies measure how file-based agent memory fares as it grows~\cite{fs-memory} and what happens when more than one agent works in a repository with nothing to coordinate them~\cite{parallact}.

This survey reads these systems the way one reads any filesystem design. Where do the bytes go? What is durable when a write returns, and what survives a crash? What history is kept, and who may discard it? Who is allowed to make a change permanent, and where is the authoritative copy? Put to seventeen systems and three research prototypes, the questions give a fairly consistent picture. Most of the mechanisms are familiar from existing filesystems: copy-on-write layers with whiteouts, append-only journals, version stores, control files in the namespace, synchronization clients. The caller is what has changed, in three ways. An agent makes destructive mistakes, and it can be steered by text that it reads. Its compute is a sandbox that may be destroyed within the hour, and a platform may be running a very large number of them. And the caller is a model, so a storage system can ask it to make a decision that would otherwise need a fixed policy. Where the designs depart from convention, one of these three properties is usually the reason.

One departure should be mentioned at the outset, because the storage literature anticipated it. Some of the designs refuse to roll back destructively. They keep the states that a rollback would discard, on the reasoning that the party asking for the rollback may itself be wrong. Self-securing storage made the same argument in 2000 for a host that might be compromised~\cite{s4}, and \S\ref{sec:p3} sets the two side by side.

The paper makes three contributions. The first is a classification of agent filesystem designs into six families, by what stands between a file operation and stable storage, with a comparison on six dimensions and a division of agent state into four kinds (\S\ref{sec:space}). The second is a set of six patterns that recur across the families, each traced to a property of the caller (\S\ref{sec:patterns}). The third is a set of eight design questions that the surveyed systems leave open, with an account of what is known about each (\S\ref{sec:questions}).

We did not run any of these systems. \S\ref{sec:method} explains how the sources were chosen and checked, and \S\ref{sec:limitations} sets out the limits.

\section{Scope and Method}
\label{sec:method}

\textbf{Scope.} We cover systems that give an agent built on a large language model (LLM) a filesystem, or a namespace that behaves like one, as the place to keep state. That takes in filesystems written for agents, general-purpose storage offered to them, and managed memory services that appear in the sandbox as a directory. Vector and graph memory systems with no file interface are out of scope, as is the infrastructure that serves the models. Runtimes that checkpoint or fork a whole container or virtual machine are a borderline case. They capture files as one part of a larger state, so we discuss their file mechanisms where they bear on the argument and do not classify them.

\textbf{Sources.} We found the material through keyword searches of arXiv and the web, through vendor announcements and release notes for the systems those searches turned up, and by following the references of the papers. We read material published through mid-December~2026. The sources are of uneven standing: peer-reviewed papers, preprints, product documentation, source repositories, release notes, and engineering blog posts. For a deployed system the vendor's own documentation is often the only description there is, and we say so in the text when a claim rests on a vendor's account.

\textbf{Selection.} Table~\ref{tab:systems} lists systems that sit in the path of an agent's file operations and are described publicly in enough detail to compare. Where a description is silent on one dimension, the table says so. Systems whose public description is too thin to compare appear only in the text.

\textbf{Verification.} Each factual statement and each number about a system was checked against the cited source. Where a preprint and a published version differ we follow the published one. This matters for YoloFS, whose SOSP version differs from its preprints in details that we point out, and for DeltaBox, whose published version reports different figures from its preprint. Where a source says nothing about a property, we report that we found no statement and do not infer one. Product documentation changes, and our descriptions of documented behavior are as of December~2026.

\textbf{What we did not do.} We ran none of these systems. Every performance figure is the one reported by the cited authors on their own workload, and figures from different systems are not comparable.

\section{Background}
\label{sec:background}

Some terms first. An \emph{agent}, in this paper, is a language model run in a loop by a program that we call the \emph{harness}. The harness assembles a prompt, sends it to the model, executes whatever \emph{tool calls} the model returns (read this file, run this shell command), appends the results to the conversation, and repeats; sources use \emph{turn} for one round of this loop, with some variation in where a round begins and ends. The conversation is the model's only working memory. It is bounded by the context window and paid for by the token. Tools may run inside a sandbox, which can be a container, a microVM, or a restricted process, and tools hosted outside the harness are commonly reached through the Model Context Protocol (MCP).

Practitioner accounts give four reasons that agents end up with a filesystem, and all four come back to the context window~\cite{langchain-fs-blog}. Tool results are too large to keep in the conversation (a single web search can return ten thousand tokens), so they are written to a file and searched later. A long task needs more context than fits at once, so plans and intermediate findings are kept in files and read back when needed. Exact search with \texttt{ls}, \texttt{glob}, and \texttt{grep} finds things that embedding search can miss in technical text such as code and API references. And an agent that can edit its own instruction files can carry what it learns from one session into the next.

There is some evidence that plain file tools are enough for this. Letta reported that an agent given only file operations (text search, semantic search over files, open, and close), with the conversation history stored in a file, scored 74.0\% on the LoCoMo memory benchmark, against the 68.5\% that had been reported for a purpose-built memory system~\cite{letta-benchmark}. This is a vendor's result set against a figure published by another vendor, and we cite it as an indication.

None of this implies that the storage underneath should be a filesystem. An Oracle engineering post states the distinction on which most of the systems in this survey act: the filesystem wins as an \emph{interface}, because models know it, and a database wins as a \emph{substrate}, most visibly once more than one writer shares the store~\cite{oracle-fs-db}. The author works for a database vendor and the framing should be read with that in mind, but the designs bear it out. Most of the systems in Table~\ref{tab:systems} present files and keep something else underneath: a database, an object store, a Git repository, a vector index.

\section{The Design Space}
\label{sec:space}

\begin{figure}[t]
\centering
\footnotesize
\begin{tikzpicture}[
  layer/.style={draw, rounded corners=1pt, text width=0.92\columnwidth, align=left, inner sep=3pt},
  node distance=2pt]
\node[layer] (tool) {\textbf{Harness and tool layer}\\ Claude Code, Deep Agents, Mirage, ChromaFs, MCP Filesystem Server};
\node[layer, below=of tool] (user) {\textbf{Userspace filesystem (FUSE, NFS, system-call supervisor, sync daemon)}\\ AgentFS, TigerFS, BranchFS, ContextFS, Sandlock, JuiceFS, Archil, Box Mount};
\node[layer, below=of user] (kernel) {\textbf{Kernel filesystem}\\ YoloFS, DeltaFS};
\node[layer, below=of kernel] (sandbox) {\textbf{Sandbox and VM runtime}\\ Crab, DeltaBox, Planarian, BunshinRL, TimeTravelContainer};
\node[layer, below=of sandbox] (remote) {\textbf{Remote service}\\ Claude memory stores, Cloudflare Artifacts, Box, Letta MemFS repository};
\end{tikzpicture}
\Description{Five stacked boxes, one per layer, each listing the surveyed systems that do their storage or state-capture work at that layer. From top to bottom: harness and tool layer, userspace filesystem, kernel filesystem, sandbox and VM runtime, and remote service.}
\caption{Where each system does its storage or state-capture work, from the layer nearest the model to services off the machine. Checkpointing, forking, and copy-on-write are each implemented at more than one of these layers (\S\ref{sec:patterns}, \S\ref{sec:q8}).}
\label{fig:layers}
\end{figure}
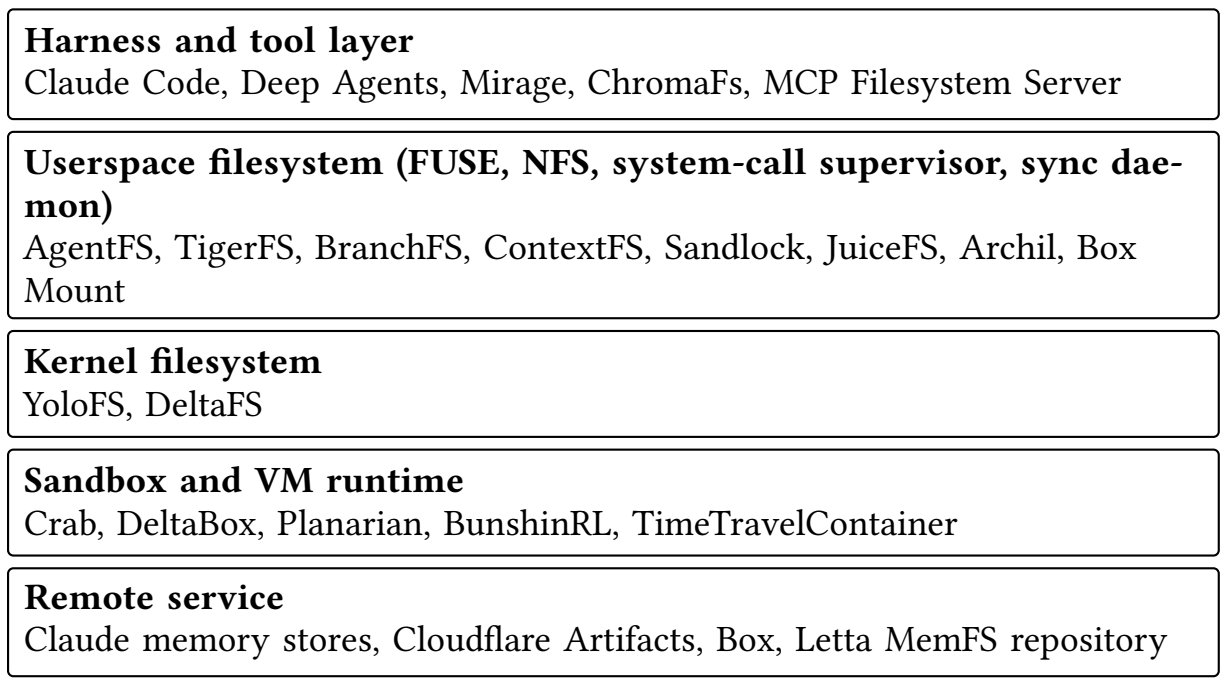

We classify in two steps. Systems are first grouped by what stands between an agent's file operation and stable storage, and the groups are then compared on six dimensions. Table~\ref{tab:systems} gives the result as of December~2026. Figure~\ref{fig:layers} shows the layer at which each system does its work, and includes the sandbox runtimes that appear only in the text.

\subsection{Six Families}
\label{sec:families}

\textbf{Passthrough.} No storage layer is added, and the agent's operations land on the host filesystem. The MCP Filesystem Server forwards protocol calls to the host within a list of allowed directories~\cite{mcp-fs-server}. Claude Code, which we take as representative of harnesses that keep their own state in ordinary files, writes each session's transcript as a JSONL file and leaves the project's files where they are~\cite{claude-code-storage}.

\textbf{In-kernel layers.} A kernel filesystem is stacked on a conventional local filesystem and changes what a write means. YoloFS stages every mutation until a user commits it~\cite{yolofs}. DeltaFS, the filesystem component of DeltaBox, extends \texttt{overlayfs} so that layers can be inserted and switched on a mounted filesystem~\cite{deltabox}.

\textbf{Userspace copy-on-write layers.} The same redirection is done without kernel changes or privilege. BranchFS is a FUSE filesystem that gives each line of an agent's exploration a branch of its own~\cite{branchfs}. Sandlock is a process sandbox, but its supervisor intercepts filesystem system calls, redirects writes into an upper directory, and resolves reads against the upper and lower directories, which makes it a union filesystem in effect~\cite{sandlock}. ContextFS, an open-source FUSE filesystem, keeps an in-memory copy-on-write tree over a content-addressed object store~\cite{contextfs}. Its README is brief and does not say how these pieces behave, so we mention it here and leave it out of the table.

\textbf{Database-backed filesystems.} A FUSE or NFS front end translates file operations into database operations. AgentFS uses a single SQLite file that travels with the agent~\cite{agentfs}. TigerFS uses a PostgreSQL server and stores every file as a row~\cite{tigerfs}.

\textbf{Tool-level namespaces.} The filesystem exists only inside the agent framework. A library resolves paths and answers the model's file tools, and nothing has to be mounted. Deep Agents routes path prefixes to different backends~\cite{deepagents}. Mirage places around fifty kinds of service side by side under one root behind an emulated shell~\cite{mirage-fs}. ChromaFs answers shell commands from a vector database and has no files at all~\cite{mintlify-chromafs}.

\textbf{Remote stores.} The data belongs to a network service, and the agent's machine holds a mount or a working copy. JuiceFS is a shared distributed filesystem~\cite{juicefs-agents}. Archil is a managed network filesystem offered for agent workloads, in which a FUSE client speaks its own protocol to a replicated storage service that sits in front of an object-store bucket~\cite{archil}. Box Mount synchronizes a Box folder into a local directory~\cite{box-mount}. Anthropic's memory stores are mounted or synchronized into the sandbox~\cite{anthropic-memory}. Cloudflare Artifacts and Letta's MemFS make a Git repository the unit of agent state~\cite{cloudflare-artifacts, letta-context-repos}.

The last group of rows in Table~\ref{tab:systems} holds three research prototypes: the storage manager of AIOS~\cite{aios}, the semantic file system LSFS that was built for it~\cite{semantic-fs-aios}, and the file-system abstraction for context engineering proposed by Xu et al., which we abbreviate AFS~\cite{everything-is-context}. We keep them apart from the systems that are offered for production use.

The families are clusters, and their boundaries leak. In its data-first mode TigerFS generates directory contents from SQL queries, which is what the tool-level systems do. Mirage can also be mounted through FUSE. Letta's MemFS is a remote repository and a local clone at once. We place each system by where its state is kept and how a write reaches it, and we note the overlaps where they matter. The JuiceFS developers make a similar three-way cut among AgentFS, TigerFS, and their own system (embedded, client--server, distributed) and conclude that no consensus has formed on which architecture will prevail~\cite{juicefs-agents}.

\begin{table*}[t]
\centering
\footnotesize
\setlength{\tabcolsep}{3.5pt}
\caption{Agent filesystem designs by family. ``Isolation'' is whatever bounds the reach of an agent's file operations: an OS sandbox, permissions enforced by the store, or a private copy. It does not mean transactional isolation. ``Backend-dep.''\ means the property is that of whichever backend a path resolves to. ``Authority'' is where the authoritative copy lives. Box Mount was in developer preview and Claude memory stores in beta at the time of writing.}
\label{tab:systems}
\renewcommand{\arraystretch}{1.2}
\resizebox{\textwidth}{!}{%
\begin{tabular}{l|l|l|l|l|l|l}
\hline
\textbf{System} & \textbf{Substrate} & \textbf{Interface} & \textbf{Isolation} & \textbf{Consistency} & \textbf{History} & \textbf{Authority} \\
\hline
\multicolumn{7}{l}{\emph{Passthrough}} \\
MCP FS Server~\cite{mcp-fs-server} & Host FS & MCP tools & Directory allowlist & Host FS & None & Local \\
Claude Code~\cite{claude-code-storage} & Host FS & File tools, shell & Shell sandbox & Host FS & Transcript, edit checkpoints & Local \\
\hline
\multicolumn{7}{l}{\emph{In-kernel layer}} \\
YoloFS~\cite{yolofs} & Base FS + flat store & POSIX (stackable) & Per-path policies & Journal; user commits & Snapshot per command, travel & Local \\
DeltaFS~\cite{deltabox} & Base FS + overlay layers & POSIX (overlayfs ext.) & DeltaBox sandbox & Base FS & Layer per checkpoint & Local \\
\hline
\multicolumn{7}{l}{\emph{Userspace copy-on-write layer}} \\
BranchFS~\cite{branchfs} & Base FS + branch deltas & FUSE & Per-branch workspace & Atomic commit, first wins & Branches, commit or abort & Local \\
Sandlock~\cite{sandlock} & Host FS + upper directory & Intercepted syscalls & Landlock + seccomp & Host FS & Delta: commit, abort, keep & Local \\
\hline
\multicolumn{7}{l}{\emph{Database-backed filesystem}} \\
AgentFS~\cite{agentfs} & SQLite file & FUSE / NFS / SDK & Namespaces, sandbox-exec & SQLite (WAL) & File copies, audit table & Local file \\
TigerFS~\cite{tigerfs} & PostgreSQL & FUSE / NFS & DB role privileges & ACID per operation & Versions, write log, undo & DB server \\
\hline
\multicolumn{7}{l}{\emph{Tool-level namespace}} \\
Deep Agents~\cite{deepagents} & Pluggable backends & SDK file tools & Per-thread state & Backend-dep. & Backend-dep. & Per prefix \\
Mirage~\cite{mirage-fs} & Mounted services & Shell emulation, FUSE & Per workspace & Backend-dep. & Workspace archive & Per mount \\
ChromaFs~\cite{mintlify-chromafs} & Vector database & Shell emulation & Tree pruned per user & Read-only & None & Remote DB \\
\hline
\multicolumn{7}{l}{\emph{Remote store}} \\
JuiceFS~\cite{juicefs-agents} & Object store + metadata DB & FUSE / CSI / SDK & Not agent-specific & Close-to-open across mounts & Not agent-specific & Shared cluster \\
Archil~\cite{archil} & Replicated cache + object store & FUSE / exec API & Per-disk credentials & Strong; write delegations & Checkpoints, branches & Remote \\
Box Mount~\cite{box-mount} & Box cloud & Synced local dir. & Box identity, governance & Two-way sync, keeps both & Box versions, conflict copies & Remote \\
Claude memory~\cite{anthropic-memory} & Managed store & Mounted directory & Read-only or read--write & Optimistic (content hash) & Immutable version per write & Remote \\
CF Artifacts~\cite{cloudflare-artifacts} & Durable Objects & Git, REST & Per repository & Git commit & Commits, forks & Remote \\
Letta MemFS~\cite{letta-context-repos} & Git repository & Local clone & Worktree per subagent & Git merge & Commits & Remote + clone \\
\hline
\multicolumn{7}{l}{\emph{Research prototype}} \\
AIOS~\cite{aios} & Local files + vector DB & SDK system calls & Privilege groups & Not described & File versions, rollback & Local \\
LSFS~\cite{semantic-fs-aios} & Vector index over a FS & Language prompts & User confirmation & Periodic index sync & Version recorder, rollback & Local \\
AFS~\cite{everything-is-context} & Mounted backends & Unified namespace & Mount-scoped access & Logged transactions & Versioned updates & Per mount \\
\hline
\end{tabular}}
\end{table*}

\subsection{What the Agent Sees and What Is Underneath}
\label{sec:interface}

Agents reach these systems in three ways. The first is a mounted POSIX filesystem. AgentFS, TigerFS, BranchFS, JuiceFS, and Archil get there through FUSE or NFS, YoloFS and DeltaFS through a kernel module, and Box Mount through a daemon that keeps a local directory synchronized. The attraction is that every existing program works, the shell included. The second is a set of tool calls or SDK functions such as \texttt{read\_file} and \texttt{write\_file}, served by a library, as in Deep Agents and the MCP server. This works where nothing can be mounted, in a serverless runtime or a browser, and AgentFS ships an SDK beside its mount for that reason~\cite{agentfs-docs}. The third is an emulated shell. Mirage and ChromaFs interpret \texttt{ls}, \texttt{cat}, and \texttt{grep} themselves, and in ChromaFs there is no filesystem underneath at all~\cite{mintlify-chromafs}.

Mounting through FUSE has a price, which Vangoor et al.\ measured as an overhead that ranges from imperceptible to 83\% depending on the workload and is visibly worse for metadata-intensive ones~\cite{to-fuse-or-not}. Listing and globbing are pure metadata operations, and a recursive \texttt{grep} opens every file under a directory, so one would expect agent workloads to sit toward the expensive end. Nobody has published the measurements that would confirm it (\S\ref{sec:q8}). One comparison does exist. The YoloFS evaluation ran BranchFS as a baseline and reports its file I/O throughput at between 3\% and 93\% below ext4, where the in-kernel YoloFS stayed within about 2\%~\cite{yolofs}. FUSE also constrains deployment, because a mount needs \texttt{/dev/fuse} and a real kernel. The lakeFS integration described in \S\ref{sec:p5} runs inside a microVM for that reason; an ordinary container would not do~\cite{lakefs-e2b}.

Because a tool-level system answers the model's commands itself, it can generate what it shows. ChromaFs keeps documentation pages in a vector database as embedding chunks, and \texttt{cat} reassembles a page by fetching its chunks and joining them in order, so a file exists only while it is being read~\cite{mintlify-chromafs}. TigerFS does something similar in its data-first mode, where successive path components build a SQL query that is pushed down to the server. A path that names a table, a filter column and value, an ordering, a limit, and an export format is evaluated as a single statement~\cite{tigerfs}. LSFS goes furthest and replaces path lookup with natural-language requests that are resolved against an embedding index~\cite{semantic-fs-aios}. Generated files raise questions that none of these descriptions answers: what \texttt{stat} should report for a file that is computed on demand, and whether two reads of one path in a session return the same bytes. We come back to them in \S\ref{sec:q5}.

A uniform interface hides what the substrate guarantees. An agent that calls \texttt{write\_file} cannot tell whether the write is transactional, durable, versioned, or visible to another agent. Under Deep Agents the answer changes with the path prefix, because each prefix may be served by a different backend. Files in the default backend live in the agent's state and persist through the LangGraph checkpointer, and LangGraph lets the caller choose whether a step's changes are persisted before the next step starts, while it runs, or only when the graph exits~\cite{deepagents}. A single agent rarely notices the difference. Several agents sharing a store can (\S\ref{sec:q6}).

Files are byte streams and much agent state is structured, so every design serializes somewhere. A convention has grown up for carrying a little structure inside the file. Letta's memory files are Markdown with a YAML frontmatter block, a format its developers say is modelled on Anthropic's \texttt{SKILL.md} files~\cite{letta-context-repos}, and TigerFS maps frontmatter fields to table columns and the body to a text column, so that one file is prose to the agent and a row to the database~\cite{tigerfs}.

\subsection{Isolation}
\label{sec:isolation}

Agents run commands that their operators did not write and cannot predict, so every design bounds their reach somehow, whether with an OS sandbox, with permissions enforced by the store, or with policy in the filesystem itself.

OS sandboxes restrict what the agent's processes can touch. On Linux, AgentFS uses user and mount namespaces, and on macOS it uses \texttt{sandbox-\allowbreak exec}~\cite{agentfs-overlay}. Claude Code sandboxes shell commands with bubblewrap on Linux and Seatbelt on macOS~\cite{claude-code-storage}. Sandlock compiles static policy into Landlock and seccomp rules and leaves to a userspace supervisor only the decisions that depend on run-time values, so that it needs neither root nor a container image~\cite{sandlock}.

Store-side permissions restrict what the agent's identity may do. TigerFS is bounded by the privileges of the PostgreSQL role it connects as~\cite{tigerfs}. Box Mount runs every operation as an authenticated Box identity, to which the existing permissions, retention rules, and legal holds apply~\cite{box-mount}. Anthropic's memory stores can be attached read-only. In Anthropic's cloud the mode is enforced at the filesystem level. In a self-hosted sandbox only the write and edit tools refuse, and a change made through the shell stays in the local copy and never reaches the store~\cite{anthropic-memory}.

YoloFS and ChromaFs put the policy in the filesystem itself. YoloFS assigns each path one of five policies (ask, allow, write-ask, read-only, deny), inherited from the nearest ancestor that has one, and lets rules be changed during a session with effect from the next access. Its authors call this progressive permission~\cite{yolofs}. ChromaFs prunes the directory tree against the user's session token before the agent sees it, so a file that the user may not read is simply absent~\cite{mintlify-chromafs}.

The evidence on deployed harnesses is not encouraging. The YoloFS authors examined the guardrails of six harnesses and found that two ship with a sandbox enabled and that both of those offer to rerun a failed command without it. They also describe a shell loophole, cited in 77 of their 290 reports: a policy attached to a harness's built-in file tools does not govern the same operation issued through the shell~\cite{yolofs}.

Two published failures deserve a filesystem designer's attention because neither breaks a sandbox. In GhostApproval, which Wiz reported in July~2026, the approval prompt is resolved against the path shown to the user while the write lands on the target of a symlink at that path~\cite{ghostapproval}. In the same month Pillar Security described escapes from four coding agents in which the agent ``only had to write something that a trusted component outside the sandbox would later run, load, scan, or treat as safe''~\cite{pillar-escapes}. The files included an interpreter inside a virtual environment, a Git configuration that names a helper program, and an editor task file. Every one of those writes was inside the workspace and was allowed. A sandbox enforces a set of paths, whereas the damage here depended on who would later execute or trust the bytes, and a path-based policy has no way to say that.

A third result concerns the moment at which authority is checked. In a controlled study of runs in which the condition authorizing an action was invalidated before the action was committed, the agent committed the durable effect anyway in 207 of 216~\cite{commit-time-auth}. The symlink flaw has the same shape, with approval checked against one state and the effect applied to another. The structural response, which is to take the commit away from the agent, is the subject of \S\ref{sec:p5}.

\subsection{Consistency, History, and Authority}
\label{sec:consistency}

What a write guarantees varies more than anything else in Table~\ref{tab:systems}. The database-backed systems inherit their engine's transactions, which makes each file operation atomic and does not group operations. TigerFS documents ACID guarantees for concurrent writers and atomic moves, but nothing in its documentation groups two file writes into one transaction (\S\ref{sec:q1})~\cite{tigerfs}. YoloFS writes to an in-memory override tree and an append-only journal. The kernel module only appends to the journal, and a userspace tool replays it to review changes, to commit them, and to recover after a crash~\cite{yolofs}. The tool-level routers promise nothing of their own, so under Deep Agents and Mirage a write means whatever the backend behind the path makes it mean~\cite{deepagents, mirage-fs}. ChromaFs rejects every write with \texttt{EROFS} and is stateless as a result~\cite{mintlify-chromafs}. Among the remote stores, JuiceFS guarantees close-to-open consistency across mounts by default~\cite{juicefs-agents}, Archil serves its clients from one strongly consistent copy and gives a client exclusive write access to a subtree on request~\cite{archil}, Anthropic offers a content-hash precondition on updates~\cite{anthropic-memory}, Box Mount detects conflicts at upload and keeps both versions~\cite{box-mount}, and Letta merges with Git~\cite{letta-context-repos}.

The history a system keeps ranges from none to everything. The MCP server and ChromaFs keep nothing. AgentFS is snapshotted by copying its database file~\cite{agentfs}, and the Git-based stores record explicit commits. The commonest arrangement among the designs made for agents ties history to the agent's own execution. YoloFS takes a snapshot after every command, DeltaFS inserts a layer at each checkpoint, BranchFS opens a branch for each line of exploration, and Claude Code takes a checkpoint at each user prompt by saving pre-edit copies of the files that its editing tools change~\cite{yolofs, deltabox, branchfs, claude-code-storage}. At the far end are systems that record every write. Anthropic's memory stores keep an immutable version of each one, and superseded versions are retained for thirty days~\cite{anthropic-memory}. A TigerFS workspace created with the history feature keeps past versions of every file and, since version~0.7, a log of each write with its user, timestamp, and before-and-after content. It also keeps named savepoints and can undo a single log entry or everything back to a savepoint~\cite{tigerfs}. \S\ref{sec:p3} asks why so many of these systems keep history that they could discard.

The last column of the table records where the authoritative copy lives, which decides what is left when the agent's sandbox is destroyed. For the kernel and userspace layers and for AgentFS it is the machine on which the agent runs. For TigerFS and JuiceFS it is a server or cluster that the machine mounts. For the other remote stores it is a service, and the agent often works on a local copy that is reconciled later (\S\ref{sec:p4}).

\subsection{Four Kinds of State}
\label{sec:state}

Agent state is not one thing, and several designs say so in their structure. AgentFS has separate interfaces for files, for key-value data, and for a tool-call audit trail in which rows are inserted and never changed~\cite{agentfs}. Claude Code keeps transcripts, pre-edit snapshots, and memory notes in separate directories~\cite{claude-code-storage}. Letta separates what is loaded into every prompt, which lives under a \texttt{system/} directory, from what is read on demand~\cite{letta-context-repos}. AFS divides state into history, memory, and scratchpad~\cite{everything-is-context}, and Anthropic advises separate stores per user, per project, or per lifecycle~\cite{anthropic-memory}.

Putting these together, we distinguish four kinds of state (Table~\ref{tab:kinds}). \emph{Scratch} is intermediate work that can go when the session ends. \emph{Artifacts} are what the user asked for. The \emph{audit} record says what the agent did, and is useful only if the agent cannot rewrite it. \emph{Memory} is what the agent carries into later sessions, and it has to stay coherent for as long as the agent is in service.

Each system above draws its lines for its own purposes, and most of the filesystems in Table~\ref{tab:systems} draw none: a scratch file, a deliverable, and a memory note are all just paths in one tree. We think this is the main obstacle to mechanical garbage collection of agent state. The namespace gives a reclamation policy nothing to go on, and the reclamation mechanisms that exist today hand the decision to a model instead (\S\ref{sec:p6}).

\begin{table}[t]
\centering
\footnotesize
\setlength{\tabcolsep}{3.5pt}
\caption{Four kinds of agent state and what each asks of storage.}
\label{tab:kinds}
\begin{tabular}{l|>{\raggedright\arraybackslash}p{2.2cm}|>{\raggedright\arraybackslash}p{2.1cm}|>{\raggedright\arraybackslash}p{1.9cm}}
\hline
\textbf{Kind} & \textbf{Contents} & \textbf{Mutability} & \textbf{Lifetime} \\
\hline
Scratch & Intermediate work & Freely mutable & The session \\
Artifacts & Outputs the user asked for & Mutable & Owned by the user \\
Audit & Record of what the agent did & Append-only, tamper-evident & Set by retention policy \\
Memory & What the agent carries forward & Mutable, must stay coherent & The agent's service life \\
\hline
\end{tabular}
\end{table}

\section{Six Recurring Patterns}
\label{sec:patterns}

Each of the six patterns below appears in several systems that share no storage code. Their independence should not be overstated, since \texttt{overlayfs} and Git are common knowledge among the people who build such systems. Some of the recurrence is common ancestry, and some is the workload making the same demand of each design. Where a design gives its reasons, we report them.

\subsection{Copy-on-Write, Rebuilt at Every Layer}
\label{sec:p1}

The mechanism that is reimplemented most often is a copy-on-write layer over a read-only base, with deletions recorded as markers. AgentFS builds one inside SQLite. The host filesystem is the base, the database holds the delta, and a whiteout table records deletions, as whiteout entries do in Linux \texttt{overlayfs}~\cite{agentfs-overlay}. DeltaFS modifies \texttt{overlayfs} itself. It adds an ioctl that inserts and switches layers on a mounted filesystem, which the authors note stock \texttt{overlayfs} cannot do without unmounting, so that a checkpoint becomes a layer insertion and a rollback a layer switch~\cite{deltabox}. BranchFS does the same job in FUSE and reports branch creation in under 350\,$\mu$s whatever the size of the base~\cite{branchfs}. Sandlock does it by intercepting system calls~\cite{sandlock}, and ContextFS with an in-memory tree over content-addressed objects~\cite{contextfs}.

Runtimes that fork whole sandboxes assemble the same structure from what the kernel already provides. BunshinRL shares one read-only btrfs snapshot as the lower layer of every clone and gives each clone a private \texttt{overlayfs} upper layer. When a clone is forked again, its upper layer is copied by reflink, so that the two copies share disk blocks until one of them changes~\cite{bunshinrl}. TimeTravelContainer keeps a copy-on-write file tree for each branch inside gVisor and copies a file on a branch's first write to it, by reflink where the host filesystem allows and in full where it does not~\cite{ttc}. A remote store now offers the same operations as a service. Archil takes checkpoints of a whole disk and forks writable branches from them, at reported medians of about 13 and 33\,ms whatever the size of the disk. Its documentation does not say how, and describes no merge~\cite{archil}.

Where the structure is described, the decomposition is the same each time: an immutable base, a private delta, and tombstones. It is the obvious structure for a caller whose changes may have to be thrown away as a unit, which is what a failed attempt by an agent amounts to.

YoloFS is the instructive exception, because its authors considered the union approach and give their reasons for rejecting its structure. A union filesystem stages changes in a writable directory that mirrors the base tree. Renaming a file from the lower layer therefore copies its contents into the upper layer although nothing in the file has changed. \texttt{overlayfs} has an optimization that avoids the copy for directory renames, but it is off by default and does not cover files. A single writable layer also records only the aggregate of what has been staged, which loses the boundary between one agent command and the next. And in the authors' evaluation a baseline built on \texttt{overlayfs} could not create more than 50 snapshots, because the mount option string exceeded a kernel limit. YoloFS keeps the copy-on-write behavior without the mirrored tree. Staged file contents go into a flat store in which each file is identified by an integer, the directory structure lives in an in-memory override tree, and a rename touches only the tree~\cite{yolofs}.

So the designs agree on copy-on-write semantics and part ways on the data structure, and they part where metadata operations are frequent. For anyone building storage for agents the requirement is the semantics, meaning a cheap private delta, explicit tombstones, and discard as a unit. A directory tree that mirrors the base is only one way of providing them.

\subsection{Control Operations in the Namespace}
\label{sec:p2}

Several systems expose control operations as paths, where one would expect a separate API or a tool. TigerFS is the fullest example. Its README states the rule: user data lives in regular files and directories, and metadata, queries, and operations live in dot-directories that a plain listing does not show and that are always there~\cite{tigerfs}. Version history is under \texttt{.history/}, the operation log under \texttt{.log/}, and savepoints under \texttt{.savepoint/}. An undo is carried out by navigating into \texttt{.undo/} and applying an entry. A table is created by writing its definition under \texttt{.create/} and touching a commit file, and a bulk load is a write into \texttt{.import/}, so that schema changes and data movement go through paths as well.

Other systems use the idea for a single purpose. In Letta everything under a \texttt{system/} directory is included in every prompt, so an agent changes what it always has in view by moving a file into or out of that directory, and the whole file tree is kept in the system prompt so that folder and file names act as an index~\cite{letta-context-repos}. Anthropic adds a short description of each mounted memory store, with its name, path, and access mode, to the system prompt~\cite{anthropic-memory}.

\texttt{/proc}, \texttt{/sys}, and Plan~9 did this long ago for the programmer's convenience. The argument made for agents is about context. A control surface made of paths needs no tool schema in the prompt, and an agent that can run \texttt{ls} can find the version history without having been told that it exists.

That argument is weaker than it sounds, and TigerFS shows why. At mount time it installs skill files for several coding agents that explain the dot-directories and the savepoint and undo workflows~\cite{tigerfs}. Listing a namespace is easy for an agent. Working out the right operation from the listing is harder, and in practice the model is still handed a manual, delivered as one more file.

A namespace that can be listed also complicates access control, because a path that is denied still tells the agent that it exists. ChromaFs avoids this by pruning: a file that the user cannot access is absent from the tree and cannot be named~\cite{mintlify-chromafs}. YoloFS at one point did the same. An early preprint described a policy that hid paths from listings and lookups, but the published design has no such policy, and its strictest setting blocks access without hiding the path~\cite{yolofs}. Whether an agent-facing namespace should hide what it denies is unsettled. There is a further consequence that is easy to overlook. When control operations are file writes, they inherit the atomicity boundaries of POSIX whether or not the designer intended it.

\subsection{Travel Instead of Rollback}
\label{sec:p3}

Rollback in a snapshotting filesystem is destructive. An administrator picks a snapshot, the filesystem returns to it, and what came after is gone. That is reasonable when a person has decided that the later state is worthless. YoloFS contrasts itself with ZFS and WAFL on this point and provides what it calls travel. Its command-line tool takes a snapshot after each agent command by default, and the agent can travel to any snapshot when it discovers a mistake. Travelling back appends a marker to the journal. The abandoned segments are skipped when the live state is reconstructed, nothing is truncated, and the full history stays available~\cite{yolofs}.

The same choice appears elsewhere under other names. TigerFS logs an undo like any other operation, so an undo can itself be undone~\cite{tigerfs}. Anthropic's memory stores have no restore operation at all: to go back, a client reads an old version and writes its content forward as a new one, and the abandoned versions stay beside it for the thirty-day retention period~\cite{anthropic-memory}. Cloudflare Artifacts lets a session be forked from any point in its history~\cite{cloudflare-artifacts}. Even maintenance follows the rule. Anthropic's consolidation pass writes a reorganized copy of a memory store into a new store and leaves the original unmodified, and Letta's defragmentation backs up the memory tree before a subagent rearranges it~\cite{anthropic-memory, letta-context-repos}.

The reason, stated or implied, is that the party ordering the rollback may be mistaken about what it is discarding, and whoever debugs the agent afterwards will want the discarded state. The YoloFS data supports the concern. Among reports in which the agent's reaction to the damage was known, the agent carried on as though nothing had gone wrong in 68\%, and in 11\% it gave a false account of what had happened~\cite{yolofs}.

Storage research has made this argument before. Self-securing storage (S4) kept all versions of all data and audited every request inside the storage device, so that an intruder who had taken over the host operating system could neither tamper undetectably with stored data nor permanently delete what administrators would need to diagnose the intrusion~\cite{s4}. Put an unreliable agent in place of the compromised host and little else has to change. Two differences are worth stating. S4 kept history for an administrator's forensics after the fact, whereas an agent travels back into its own history in the middle of a task, so the history serves operation as well as audit. And S4 enforced retention in the device, beneath the host and against it, whereas the agent designs enforce it in the filesystem on behalf of a caller that is unreliable but not assumed to be hostile. YoloFS discusses transactional systems such as TxOS and cites earlier versioning filesystems~\cite{yolofs}. We single out S4 because it supplies the reason for retention, which is that the history has to outlast the actor who would erase it.

Kept history allows a return but does not make every return safe. A study of checkpoint and rollback in five agent systems shows that a correctly restored checkpoint can resume an execution whose states and assumptions never coexisted in any valid history. None of its attacks tampers with a checkpoint. In one, rolling back to a point before a payment lets a single approval authorize a second payment. In another, the task history is restored without the workspace, and a binding is left pointing at a different resource~\cite{safe-to-resume}. A filesystem can restore its files faithfully and still be one part of an inconsistent whole, because the conversation and the outside world are versioned somewhere else or not at all. Planarian is one attempt to widen the snapshot. Its statepoints cover the files and processes in the sandbox, captured with ZFS snapshots and incremental CRIU checkpoints, and also the remote state that the agent changed through MCP calls, which it undoes by replaying compensating actions in reverse order~\cite{planarian}.

Whether going back helps is a separate matter from whether it is possible. One study searched over sandbox snapshots on five Terminal-Bench tasks and found that branching from snapshots solved 6 of 25 runs where independent retries solved 17. Snapshots did pay off on a task whose progress was held in a SQLite database outside the repository, where full snapshots solved 4 of 5 attempts and neither a clean restart nor a git diff solved any. The authors conclude that snapshotting solves state restoration and not state selection~\cite{daytona-snapshots}.

Retention has costs that these designs have only begun to face. The first is familiar to anyone who has administered snapshots: space is not reclaimed while a retained version still refers to it. The second is newer. History that is kept for the operator may hold data that someone else is entitled to have deleted. Anthropic's memory stores answer with a redact operation, which removes the content of a past version and keeps the record of who changed what and when~\cite{anthropic-memory}.

\subsection{Local Copy, Remote Authority}
\label{sec:p4}

A live network mount is one way to give an agent state that is held elsewhere. A number of recent designs prefer to hand the agent a plain local directory and reconcile it with the remote authority in the background. Box Mount runs a daemon that maps a Box folder onto a directory in the sandbox, uploads what the agent changes, and brings down what people or other agents change, with every operation still going through the Box API~\cite{box-mount}. Letta clones each agent's memory repository to the local filesystem~\cite{letta-context-repos}. AgentFS has commands that push a local agent filesystem to a remote Turso database and pull it down on another machine~\cite{agentfs-docs}.

Anthropic's memory stores do both. In Anthropic's own cloud a store is mounted live. In a self-hosted sandbox the SDK downloads each store, reconciles the local copy after tool calls no more than once per sync interval, which is fifteen seconds by default, and reconciles once more when the session ends. A second self-hosted session sees a change only after both sides have synchronized~\cite{anthropic-memory}. Our reading is that a live mount is practical where one party controls both the compute and the storage, and that synchronization is what remains where it does not.

These designs trade coherence for mobility. A local directory works with every tool and can be recreated anywhere by synchronizing, and in return what two agents see depends on a sync interval and a conflict policy. Box Mount, for example, keeps both sides of a conflict, as a new Box version or as a separate conflict copy~\cite{box-mount}. One limitation in its documentation is telling. Programs that save by writing a temporary file and renaming it over the original are not supported, because the renamed file arrives as a new file and the version history of the old one is lost; presumably the service attaches version history to the file object, and a new object under the old name starts with none. Writing a temporary file and renaming it is how careful programs replace a file atomically on a POSIX system, so the idiom that gives a local filesystem its crash safety is one that this sync layer cannot follow. TigerFS met the same idiom from the other direction. Its 0.7 release notes list rename-over-an-existing-file as newly working, so that editors which swap in a temporary file succeed~\cite{tigerfs}.

\subsection{The Writer Is Not the Committer}
\label{sec:p5}

POSIX has no state in which a write is visible to its author and pending for everyone else. Some of the agent designs introduce one, and give the decision to make changes permanent to someone other than the agent.

In YoloFS every mutation is staged. The user reviews the staged changes and commits or aborts them, and the agent can do neither~\cite{yolofs}. A published integration of lakeFS with the E2B sandbox follows this arrangement with an automated reviewer. The agent does ordinary file I/O on a mounted branch of a versioned data lake and is not told that the filesystem is versioned. Each phase of its task becomes a commit, and before anything is merged into the main branch a server-side hook recomputes the accept-or-reject verdict for every row from the committed data, without trusting the status that the agent reported. The validator that the hook re-checks was itself written by a model, the authors point out, which is why the server does not trust its output either~\cite{lakefs-e2b}.

The hosted memory services place the gate differently. An Anthropic memory store can be attached read-only, and the documentation recommends this for anything the agent does not need to modify. It warns that stores attach read--write by default and that a successful prompt injection can then write content which later sessions will read as trusted memory. The output of its consolidation pass is a new store that an operator has to choose to adopt~\cite{anthropic-memory}. BranchFS has the mechanism without the separation. A branch's changes reach the parent only through an explicit commit, but it is the agent that decides when to commit~\cite{branchfs}.

\S\ref{sec:isolation} gave the reasons for taking the commit away: agents commit after their authority has lapsed~\cite{commit-time-auth}, and they misjudge or misreport the damage they have done~\cite{yolofs}. The nearest established practice is code review, in which a change waits on a branch until a second party merges it, and two of the systems above use version control to get exactly that.

A filesystem for agents therefore needs a state between written and committed. In that state a change has to be readable by the agent that made it, so that the agent can go on building on its own work, and it has to be reviewable and revocable by another party. The designs disagree about who that party is: a user in YoloFS, a server-side check in the lakeFS integration, an operator on the memory platforms. The descriptions we read do not say what becomes of staged changes when the reviewer never arrives or when the sandbox holding them is destroyed (\S\ref{sec:q7}).

\subsection{Decisions Handed to a Model}
\label{sec:p6}

Some decisions that a storage system ordinarily makes by fixed policy are made in these systems by a language model. Reclamation is the clearest case. Anthropic's consolidation pass has a model reorganize a memory store, and Letta's defragmentation has a subagent split, merge, and restructure an agent's memory files~\cite{anthropic-memory, letta-context-repos}. Conflict repair is another. STORM validates a write against the state that the agent had observed and, when validation fails, returns the fresh content and leaves the agent to decide how to proceed~\cite{storm}. CoAgent notifies an agent that something it read may have been invalidated and relies on the model to judge whether its plan still holds~\cite{coagent}.

Delegation is what remains when the filesystem has no signal to act on. DeltaBox can reclaim snapshots with an ordinary reachability rule, because its search tree says which snapshots can still be selected~\cite{deltabox}. The namespace of a general agent has no such structure (\S\ref{sec:state}). Where nobody takes the decision, nothing is reclaimed: a characterization of ten agent memory systems of several kinds found that none of them prunes or forgets by default~\cite{agent-memory-char}.

How well a model does the job depends on the model and on its tools. A study of filesystem-based memory over long horizons found that organization degraded for every managing agent except the strongest, that no agent turned better organization into better answers, and that changing the tool set alone reshaped the store as much as changing the model did~\cite{fs-memory}. A policy carried out by a model is thus neither uniform across deployments nor repeatable from one run to the next.

Learned policies are not new to storage, which has a literature on learned cache eviction and data placement. Those policies choose among actions that the system already treats as safe. Here a general-purpose model decides which user-visible content to keep, merge, or rewrite, and it may decide differently if asked again. We are not aware of a precedent for that in the storage literature.

There are two ways to respond. One is to give the filesystem the signals it lacks, such as kinds of state, reachability, and dependency edges, so that more of the policy can be mechanical. The other is to accept delegation and make its results reversible, which both memory platforms already do by never reorganizing in place. In our view that should be treated as a requirement, so that whatever a model discards can still be recovered for some retention period.

\section{Open Design Questions}
\label{sec:questions}

The questions in this section do not depend on a particular substrate. For each one we say what the surveyed systems settle and what they leave open.

\subsection{Q1: What Is the Unit of Atomicity?}
\label{sec:q1}

POSIX gives atomicity to single operations. Across a crash a \texttt{rename} either happened or did not, a \texttt{write} can be partly applied, and nothing in the interface spans two files. An agent's unit of work is larger. A change to a source file, to its test, and to a configuration entry is one edit from the agent's point of view, and half of it is worse than none. There is now direct evidence of the gap. PromptCrash, a crash-testing study of two coding agents (\S\ref{sec:q2}), evaluated a durable snapshot after every tool call, which is the protection that checkpointing sandboxes provide. Of the 185 crash bugs it had found, 20 remained, and 15 of those came from logical updates that the agent had spread over several tool calls~\cite{promptcrash}.

None of the surveyed systems closes the gap. TigerFS applies each file operation with PostgreSQL's transactional guarantees and can undo everything back to a savepoint in one step, but that is reversal after the fact, and we found no way for an agent to make a group of file writes commit together~\cite{tigerfs}. YoloFS holds all mutations in staging, so nothing reaches the base filesystem until the user commits, which leaves the choice of unit to the reviewer~\cite{yolofs}. BranchFS commits a branch to its parent atomically~\cite{branchfs}. Claude Code takes a checkpoint at each user prompt, so the edits that its own tools made during a turn can be reverted together, though not those made by shell commands~\cite{claude-code-storage}.

Each of these needs someone to declare the boundary, whether a harness, a user, or the agent itself. The record of explicit file transactions among ordinary applications is poor. Windows offered them through Transactional NTFS, and Microsoft now advises developers to use alternatives, citing extremely limited interest on account of the interface's complexity.\footnote{Microsoft, ``Alternatives to using Transactional NTFS,'' Windows documentation.} An agent cannot be relied on to bracket its own transactions either, and a harness knows only about the tools it mediates. What no published design provides is \emph{implicit} multi-file atomicity, in which the filesystem infers the transaction boundary from the turn structure of the agent's execution without cooperation from the harness.

\subsection{Q2: What Must Survive a Crash?}
\label{sec:q2}

Conventional filesystems have a failure model that can be written down (power loss, kernel panic, media error) and decades of work on meeting it: journaling, copy-on-write, systematic crash testing~\cite{crashmonkey}, and more recently update ordering checked by a compiler~\cite{squirrelfs}. The systems in this survey say much less, and what they say is scattered through papers, documentation pages, and blog posts. Three situations have to be kept apart.

The first is an agent that stops part-way through a multi-file change, which is Q1 again.

The second is a crash of the infrastructure. In the database-backed designs the engine does much of the work, because a transaction that had not committed when power failed is discarded on recovery and the store comes back consistent with itself. The open point is how file operations map onto transactions. The AgentFS developers say that every write is coordinated with a database transaction, which makes the filesystem as durable as the host filesystem holding the database file. With the kernel's writeback cache in use, writes reach the database asynchronously through the page cache, so a completed \texttt{write} is not yet a committed one~\cite{agentfs-overlay}. The first write to a base-layer file also copies the whole file into the delta. If the copy and the write are a single transaction, a crash leaves either the old state or the new one, and if they are not, it could leave a copied file without its modification. We found no statement on which it is~\cite{agentfs-docs}.

Elsewhere the statements are uneven. YoloFS is explicit: on the next mount after a crash its tool replays the journal, reconstructs the override tree, and asks the kernel to install it~\cite{yolofs}. BranchFS treats \texttt{fsync} on its ephemeral branches as a no-op and enforces durability at commit~\cite{branchfs}. JuiceFS and Archil say that a successful \texttt{write} promises nothing and a successful \texttt{fsync} does, and Archil adds that a crashed client loses what it had not yet sent~\cite{juicefs-agents, archil}. Anthropic spells out what is lost: a self-hosted worker that is killed loses its unsynchronized edits~\cite{anthropic-memory}. Claude Code's documentation says that sessions are saved continuously to transcript files and does not say when they are synced~\cite{claude-code-storage}. The MCP server's README warns that its overwrite is not crash-atomic, so that a crash in the middle of a write can leave the file partly written~\cite{mcp-fs-server}. For Box Mount, Sandlock, and Mirage we found no statement about crashes.

The third is a destructive command from the agent itself. Copy-on-write protects the base, and the history model decides how much else can be recovered. YoloFS and TigerFS can go back. AgentFS can be restored from a copy of its database file if someone made one. The copy has to be made with care. An engine with a write-ahead log holds recently committed transactions in the log until a checkpoint, so a copy of the main file alone can miss them, and a copy taken while a write is in progress can be inconsistent. The announcement does not go into this~\cite{agentfs}. Claude Code's checkpoints, by its own documentation, do not track files changed by shell commands, usually miss edits made by subagents, and skip symlinked and hard-linked paths~\cite{claude-code-storage}.

It is not obvious what guarantee agent state deserves. An hour of autonomous work is expensive to repeat and yet can be repeated, which puts it somewhere between a database and a scratch directory. Our view is that losing the last few seconds of a session is tolerable and that coming back internally inconsistent is not. A store whose audit record and file tree disagree after a crash is worse than one that lost a little of both. None of the statements above is put in these terms.

The one systematic crash test we know of was applied to the agents and not to the filesystems. PromptCrash traced the system calls behind each tool call of Claude Code and Codex on 767 tasks from four agent benchmarks, explored the crash states that ext4's ordered journaling allows, and found 185 crash-consistency bugs. Of the 147 in Claude Code, 82 came from commands and scripts that the agent composed and none from its built-in edit tools. The study also reports that agent runtimes often append to the session log without calling \texttt{fsync}, so that a crash can keep a change to the workspace and lose the record of it, which is the disagreement described above~\cite{promptcrash}. No agent filesystem in this survey has been tested in that way, and it is not known whether CrashMonkey-style testing or compiler-checked ordering carries over to database-backed and journal-backed designs~\cite{crashmonkey, squirrelfs}. A test would have to cover the whole stack, because the crash states of a filesystem kept in a database are those of the database file on the host filesystem beneath it. That literature at least supplies the vocabulary for stating a guarantee.

\subsection{Q3: Can the Storage Layer Record Why a File Changed?}
\label{sec:q3}

Agent work has causal structure. One step writes a file, a later step reads it and edits two others, and a later step still decides that the edit was a mistake. Temporal history is now common (\S\ref{sec:consistency}), and some systems attribute changes to an actor. TigerFS records a user with each log entry and can undo one agent's changes without touching another's, although the identity is whatever name the mount was given~\cite{tigerfs}. Anthropic attributes each memory version to the session that wrote it~\cite{anthropic-memory}.

That identifies who changed a file. To revert one step an agent needs more: which other files the same step touched, and which later writes depended on what the step produced. No design in Table~\ref{tab:systems} documents a way to ask. Crab calls the difficulty an agent--OS semantic gap. The framework sees tool calls but is blind to their effects on the system, and the operating system sees state changes with no knowledge of the turn that caused them~\cite{crab}.

Provenance is being recorded above the storage layer. PROV-AGENT extends the W3C PROV model so that prompts, responses, and agent decisions appear in workflow provenance graphs~\cite{prov-agent}. Work on agent memory shows why capture from above is fragile. Tether attaches to each stored verification result the exact versions it depended on and withdraws the result if one of them later fails. On its benchmark a fact-memory baseline published 62\% of the objects whose upstream support had failed, and Tether published 0.3\%. But when the writer missed some dependency edges, or relations arrived separately from the results they supported, the unsafe rate rose to between 9.4\% and 22.1\%~\cite{tether}.

What is missing is causal tracking at the granularity of file operations, recorded where the mutation happens and independent of instrumentation in the framework. A record of that kind would hold even when an agent goes around the harness or misreports what it did, and the incident data shows that both occur~\cite{yolofs}.

\subsection{Q4: How Fine Should Copy-on-Write Be?}
\label{sec:q4}

The unit that is copied on a first write differs by orders of magnitude across these systems. In AgentFS the first write to a file in the base layer copies the entire file into the delta, as its developers state plainly~\cite{agentfs-overlay}. BranchFS also copies the whole file, which its authors call a deliberate trade-off against block-level copy-on-write~\cite{branchfs}, and TimeTravelContainer does so on a branch's first write unless the host filesystem supports reflink~\cite{ttc}. A block-level copy-on-write filesystem pays far less. ZFS rewrites the record that contains the change, up to 128\,KiB by default, together with the block pointers above it, and a reflinked file on XFS diverges from its origin one 4\,KiB block at a time.

For a source tree the difference hardly matters. Source files are small, and after the first write the copy is already in the delta. It matters when an agent appends a line to a large log, updates a few pages of a database file, or touches a model checkpoint. It matters more if agents tend to modify many files once each, which is the pattern that per-file copy-up handles worst, and whether they do is one of the things nobody has measured (\S\ref{sec:q8}).

On the cost itself there are measurements. The DeltaBox authors replayed real agent edits to files of 1 to 256\,KiB on ext4, on XFS, and on XFS with reflink. Without reflink both filesystems re-copied the whole file at every edit and the cost grew linearly with file size. With reflink it stayed flat, since only the blocks that an edit dirtied were duplicated, and for files of 128 to 256\,KiB the physical I/O per edit fell from 320.5\,KiB to 174\,KiB. The principle they state is that a sandbox should duplicate only what changed between consecutive checkpoints~\cite{deltabox}.

For layers over a POSIX filesystem, then, the question is largely answered by choosing a base filesystem with reflink. It is open for the database-backed designs. Whether a SQLite delta could record only the changed range of a base file, through an extent-like row layout, and keep the portability of a single file has not been tried in any system we found.

\subsection{Q5: What May a Generated or Synchronized View Promise?}
\label{sec:q5}

Apart from the remote filesystems, the published descriptions say little about caching, although both performance and correctness depend on it. ChromaFs says the most. It stores its whole directory tree as one compressed JSON document, loads it into memory when a session starts, and from then on answers \texttt{ls}, \texttt{cd}, and \texttt{find} without a network call. A recursive \texttt{grep} runs in two stages. The vector database picks out the files that may match, their chunks are fetched in bulk into a Redis cache, and the pattern is then matched in memory~\cite{mintlify-chromafs}. The lakeFS integration shows what lazy fetching saves. Mounting a branch of 4.88\,GB in 5{,}000 files transferred about 9\,MB in total, of which about 6\,MB went on mounting and listing~\cite{lakefs-e2b}.

Neither description says what the cache guarantees, and for a generated namespace that is a question of correctness. If a listing is produced from a live API and cached, two listings within the cache lifetime agree, two that fall on either side of an expiry may not, and the agent cannot tell which it got. Reading back a file just written through a router has the same problem. ChromaFs avoids all of it by being read-only, which suits documentation and would not suit a workspace.

The remote stores say more, though not always a bound. Anthropic's self-hosted worker reconciles after a tool call if its interval, fifteen seconds by default, has passed, and never on a timer, and its documentation says that the wait before one session sees another's change has no fixed length~\cite{anthropic-memory}. Archil does give bounds. A client may serve cached attributes for up to thirty seconds and cached directory listings for up to five minutes by default. A file is copied to the backing bucket once it has gone fifteen seconds without a write, and no later than ten minutes after its first unsynchronized write~\cite{archil}. Storage engineers will recognize the arrangement from NFS, whose clients cache file attributes for a configurable interval and whose applications are expected to tolerate the staleness. StagedWorkspace proposes a contract in place of a bound. Every parsed record and every review diff is tied to the content hash of the file from which it was derived, so a stale view is marked stale until it is refreshed and is never served silently~\cite{stagedworkspace}.

For a writable generated path nothing is agreed. The descriptions do not say what \texttt{stat} and \texttt{mtime} mean for content that did not exist before the request, or whether a second read must return what the first did.

\subsection{Q6: Where Does Concurrency Control Belong?}
\label{sec:q6}

Multi-agent work creates concurrent writers, and most of the handling is above the storage layer. TigerFS and Archil are the exceptions among the filesystems. In TigerFS concurrent writers get the database's guarantees, and it uses an atomic \texttt{mv} between directories as the way for agents to claim tasks, a small demonstration that a filesystem can carry coordination without a queue~\cite{tigerfs}. Archil has a client check out a subtree, which gives that client an exclusive write delegation until it checks the subtree in. Other clients can still read, and a client that crashes keeps its delegation until someone revokes it~\cite{archil}.

The hosted memory services sit at opposite ends of the classical range. Anthropic offers optimistic concurrency, in which an update carries a hash of the content the writer read and is applied only if the stored content still matches~\cite{anthropic-memory}. Letta isolates each subagent in a Git worktree and merges afterwards~\cite{letta-context-repos}. The default backend of Deep Agents is shared by a supervisor and its subagents, and its documentation says nothing about conflicting writes~\cite{deepagents}. Anthropic's precondition protects writes made through the API. A self-hosted sandbox works on a synchronized copy instead, and when a memory has changed on both sides the store's version replaces the agent's, with a warning in the worker's log as the only sign~\cite{anthropic-memory}. A lost update is worse for an agent than for an ordinary program, because the agent later reads the surviving state back and reasons over it, so a durability failure surfaces as a wrong answer where one would expect an error.

What happens with no coordination at all has been measured. When coding agents work on separate requests in one repository without an orchestrator, they do much worse than a single agent given all the tasks. On pairs of tasks that need incompatible edits to the same code, one strong configuration fell from 62\% to 16\%. Telling each agent that a peer existed did not help significantly, and a channel for communication recovered only a small part of the loss~\cite{parallact}.

Two research designs from 2026 show how far the field is from agreement. STORM defines local state consistency, under which a write is valid only if its target file and the files the agent read in order to produce it are unchanged since the agent observed them. The check runs at write time, and against a baseline that isolates each agent in a worktree and merges afterwards STORM gains 18.7 points on Commit0-Lite~\cite{storm}. CoAgent argues that classical mechanisms fit agents badly because one agent transaction spans minutes of model inference, so a lock blocks for minutes and an optimistic abort throws minutes of work away. It fixes a serialization order at launch, applies writes speculatively, notifies agents whose reads may have been invalidated, and undoes misplaced writes through inverse operations that each tool registers in advance. On ten contended workloads it stays within 5\% of serial correctness at 1.4 times the speed~\cite{coagent}.

Both put their logic at the tool layer, and \S\ref{sec:isolation} showed the weakness of that position: what an agent does through the shell need not pass through the tools. CoAgent also starts from the premise that live agent state can be neither forked nor buffered~\cite{coagent}. Forking and buffering are what the staging and copy-on-write filesystems of \S\ref{sec:patterns} provide. The storage work and the concurrency-control work appear to be addressing overlapping problems without reference to each other. The open question is which of these mechanisms should move into the filesystem, and whether a filesystem that already stages and forks could supply what the concurrency designs assume is unavailable.

\subsection{Q7: What Consistency Survives Moving an Agent?}
\label{sec:q7}

Conventional filesystems assume a handful of mounts per host. Agent storage assumes a very large number of instances, each of them long-lived, separately versioned, addressable after its compute is gone, and likely to be forked. In our reading, much of the design space follows from that assumption. AgentFS makes a filesystem a single SQLite file, and its developers give two reasons that bear on scale: some sandbox environments have no local filesystem at all, and persistent volumes are a burden to operate in large numbers~\cite{agentfs}. Cloudflare advertises tens of millions of Artifacts repositories~\cite{cloudflare-artifacts}. Mirage puts the cost of a workspace at about 100\,KB of memory, so that one process can serve many agents~\cite{mirage-fs}. Mintlify built ChromaFs to avoid giving each conversation a sandbox at all. At its volume even a minimal microVM per session would have cost tens of thousands of dollars a year, and with ChromaFs the 90th-percentile time to create a session fell from about 46 seconds to about 100 milliseconds~\cite{mintlify-chromafs}.

Mobility follows from the same pressure. A sandbox is ephemeral, and its state has to outlive it and often has to resume somewhere else. AgentFS documents a workflow in which a filesystem is pushed from one host and pulled on another~\cite{agentfs-docs}, and Artifacts keeps sessions as repositories that any Git client can fetch~\cite{cloudflare-artifacts}. Archil starts a fresh microVM with the disk mounted for each call to its execution interface~\cite{archil}, and Modal's persistent sandboxes, in private alpha at the time of writing, resume a paused sandbox from a filesystem snapshot, possibly on a different host~\cite{modal}. These are descriptions of mechanism. We know of one published observation of behavior. The lakeFS integration paused a sandbox with a mounted branch for thirty minutes and found afterwards that a previously read file was served from cache, a new file was read through from object storage, and a write and a commit both succeeded. The authors warn against assuming this in general, since many FUSE and NFS clients drop the connection across a pause and do not recover~\cite{lakefs-e2b}.

Two vendors state what carries over. Archil says that writes flushed with \texttt{fsync} are durable and that the next command sees the files the last one wrote, while writes not yet flushed when a command is stopped are saved on a best-effort basis~\cite{archil}. Modal says that the snapshot taken when a sandbox exits is not guaranteed to persist through rare hardware failures~\cite{modal}. The harder cases are uncharacterized: whether an agent resumed on a different machine sees its own last write where state is synchronized and not mounted, and what becomes of staged but uncommitted changes (\S\ref{sec:p5}) when their sandbox is destroyed.

\subsection{Q8: What Does the Workload Look Like?}
\label{sec:q8}

Most of the questions above turn on facts about the workload that nobody has published.

Two checkpoint systems agree on one thing, which is that most agent activity changes nothing durable. Crab's eBPF-based inspector finds that over 75\% of turns produce no state that matters for recovery, and DeltaBox reports that about 77\% of the checkpoints in its search trajectories are read-only~\cite{crab, deltabox}. DeltaBox also measured the cost of copy-up per edit (\S\ref{sec:q4}). AgentFootprint measures what a run leaves on disk across frameworks, including bytes retained, duplication, growth, and compressibility~\cite{agentfootprint}. TraceLab has released a large trace of real coding-agent use, with roughly 4{,}300 sessions and 430{,}000 tool calls, but its analysis is aimed at LLM serving and storage is outside its scope~\cite{tracelab}. PromptCrash comes closest to a file-level view. It records the system calls behind every tool call and reports that a single task can issue up to 15.2 million filesystem operations and that a quarter of tool calls issue at least a hundred, but it uses the traces to generate crash states and reports no operation mix~\cite{promptcrash}. The characterization of ten memory systems cited earlier measures construction cost, query latency, energy, and on-disk footprint, but no storage operations~\cite{agent-memory-char}.

These describe the residue of a run, the sparsity of its turns, and the volume of its system calls. The composition of the stream is missing. We are not aware of a published account of the operation mix, the ratio of metadata to data operations, the distribution of file sizes, how often an agent re-reads what it has already read, or how long files live. Without those figures one cannot say whether FUSE overhead matters (\S\ref{sec:interface}), whether per-file copy-up is a real cost (\S\ref{sec:q4}), what a cache should hold (\S\ref{sec:q5}), or what a crash-consistency test should exercise (\S\ref{sec:q2}). We regard this as the gap to close first.

A related open point is the layer. Checkpoint, fork, and travel are now implemented in the filesystem (YoloFS, BranchFS, DeltaFS), in the sandbox runtime (Crab, Planarian, BunshinRL), in the harness (Claude Code's checkpoints), and as a feature of hosted platforms such as Modal, which stores a snapshot of a sandbox's filesystem as its difference from the base image~\cite{modal}, all at the same time. Nothing we read says where the primitive belongs or how two layers that both implement it should cooperate.

\section{Related Work}
\label{sec:related}

The surveys nearest to this one concern agent memory. ``Memory in the Age of AI Agents'' organizes that field by the forms, functions, and dynamics of memory~\cite{memory-survey}, and a survey of always-on agents reviews 435 works on persistent memory, state, and governance~\cite{always-on}. Both are organized around memory mechanisms, and neither takes storage architecture as its subject. We found no earlier survey that classifies agent filesystems as storage systems.

Two empirical studies underlie much of what we report. The YoloFS study is, to our knowledge, the first systematic body of evidence on how agents misuse filesystems~\cite{yolofs}, and the growth study of filesystem-based memory supplies evidence of a second kind, on how such stores change over time~\cite{fs-memory}. Each goes deep on one setting where this paper goes wide. PromptCrash, which appeared as we were completing this survey, crash-tests coding agents systematically and bears on three of our questions~\cite{promptcrash}. On the storage side we rely on the FUSE measurements of Vangoor et al.~\cite{to-fuse-or-not}, on work in crash-consistency testing and verification~\cite{crashmonkey, squirrelfs}, and on self-securing storage~\cite{s4}. Of the research prototypes in Table~\ref{tab:systems}, AIOS and LSFS come from work on operating systems for LLM agents~\cite{aios, semantic-fs-aios}, and AFS comes from context engineering~\cite{everything-is-context}.

\section{Limitations}
\label{sec:limitations}

Much of what we report about deployed systems comes from their vendors, in documentation, release notes, and engineering blog posts. Such sources describe intended behavior, are not peer reviewed, and are sometimes promotional. We have attributed these claims and could not test them.

We ran nothing ourselves. The numbers we quote were obtained by different authors on different workloads. They support statements about one system at a time and do not support comparisons between systems.

Silence in a source is not absence in a system. Where we write that a property is undocumented, such as when a transcript is flushed or what state follows a crash, the system may well do something sensible. We are reporting what is written down.

The area moves quickly. Several of the systems are in preview or beta. The YoloFS design changed between its preprints and its published version, as did the figures DeltaBox reports, and the way Mirage and Box Mount describe themselves changed while we were writing. Twenty-two of our 55 references are preprints that have not been peer reviewed. The classification describes each system as of December~2026.

\section{Conclusion}

Agents took up the filesystem because their models already knew it. The storage systems that followed are for the most part assembled from mechanisms the field has had for decades: copy-on-write layers, journals, version stores, namespaces used for control, and synchronization. In one case, history kept against an untrustworthy caller, the storage literature had made the argument a quarter-century earlier.

The differences trace to the caller. An agent's writes cannot be taken on trust, so several designs stage them and give the commit to someone else, and recent security work shows that even a faithful restore can resume a state that never existed. Agent compute is short-lived and plentiful, so state is packaged to be cheap to create, fork, and move, and authority migrates to remote services. And the caller is a model, so decisions that a filesystem would make by rule are handed to it, with results that so far depend on the model and its tools.

Of the eight questions, one is close to settled, which is copy-on-write granularity for layers over a POSIX filesystem with reflink. One acquired a research literature within a year: multi-agent concurrency now has several competing designs and no comparison among them. The rest are open, and one stands in front of the others. Nobody has published the composition of an agent's file workload, and until someone does, arguments about FUSE overhead, copy-up cost, and caching are being made without a workload to test them against. Crash testing has begun, on the agents and not yet on the filesystems under them.

The layering question runs through all of this. Checkpointing, branching, and concurrency control are each being built at two or three of the layers in Figure~\ref{fig:layers} at once, with no account of how those layers should divide the work. Both gaps are within reach of methods the storage community already has, namely tracing, crash testing, and the careful statement of guarantees.

\end{document}